\documentclass[twocolumn,superscriptaddress,longbibliography,aps,prx,floatfix,
preprintnumbers]{revtex4-2}

\usepackage[normalem]{ulem}
\usepackage{graphicx}
\usepackage{bm}
\usepackage{color}
\usepackage{xcolor}
\usepackage[T1]{fontenc}
\usepackage{amsmath}
\usepackage{amssymb}
\usepackage[utf8]{inputenc}
\usepackage{lipsum}
\usepackage{epstopdf}
\usepackage{gensymb}
\usepackage{float}
\usepackage{multirow}

\usepackage{scrextend}

\usepackage[urlcolor=blue,colorlinks=true,citecolor=blue,linkcolor=blue,pdfstartview={FitH},bookmarks=false]{hyperref}

\begin{document}

	\title{Anisotropic magnetotransport and optical response of the multiband low-carrier antiferromagnet DyPtSb}
	\author{Snehashish Chatterjee}
    \email[e-mail: ]{sneho7391@gmail.com}
    \affiliation{Institute of Low Temperature and Structure Research, Polish Academy of Sciences, ul. Okólna 2, 50-422 Wrocław, Poland}
	\author{Abhinav Agarwal}
    \altaffiliation{Snehashish Chatterjee and Abhinav Agarwal contributed equally to this work.}
   \affiliation{Institute of Low Temperature and Structure Research, Polish Academy of Sciences, ul. Okólna 2, 50-422 Wrocław, Poland}
    \author{ Raphael Borkenhagen}
   \author{Christine A. Kuntscher}
   \affiliation{Experimentalphysik II, Institute of Physics, University of Augsburg, 86159 Augsburg, Germany}
   \author{Maciej J. Winiarski}
\author{Orest Pavlosiuk}
    \author{Piotr Wiśniewski} 
\author{Dariusz Kaczorowski} 
\email[e-mail: ]{d.kaczorowski@intibs.pl}
	\affiliation{Institute of Low Temperature and Structure Research, Polish Academy of Sciences, ul. Okólna 2, 50-422 Wrocław, Poland}
    	
	\begin{abstract}
	We report a combined study of the magnetic, electrical transport, optical reflectivity, and electronic properties of single-crystalline DyPtSb, a half-Heusler antiferromagnet that orders at 2.2 K. The electrical resistivity exhibits semiconductor-like behavior and the Hall response becomes strongly nonlinear at low temperatures, indicating multiband transport with hole and electron type pockets. Angular magnetoresistance measurements revealed occurrence of two-fold and four-fold symmetry components, both of which change sign near magnetic field of 4~T at 2~K, suggesting a field-induced modification of the electronic structure near the crossover from the antiferromagnetic to the spin-polarized regime. The optical spectroscopy revealed a temperature-dependent plasma edge and a Drude response, consistent with the bulk electrical transport data. In contrast to the characteristic feature of three-dimensional Dirac and Weyl semimetals, the optical conductivity of DyPtSb does not exhibit clear linear-in-frequency behavior at low energy. The results of ab-initio electronic band structure calculations revealed that the compound is a narrow-gap semiconductor, showing pronounced anisotropy of valence bands and strong sensitivity to magnetic polarization. DyPtSb was characterized as a multi-band low-carrier antiferromagnet whose electrical transport properties are closely tied to the evolution of its electronic structure.
	
	\end{abstract}
	\maketitle
	
\section{Introduction}	
 Rare-earth-based half-Heusler (HH) compounds with the MgAgAs-type crystal structure (space group F$\bar{4}3m$) have attracted considerable attention because they exhibit a wide variety of physical properties, including superconductivity, heavy-fermion behavior, thermoelectricity, and nontrivial electronic states ~\cite{Xiao2010, Liu2016, Hirschberger2016, Nakajima2015, Pavlosiuksc, Pavlosiuk2016, Fu2015, Bos2014, Canfield1991, Movshovich1994}. Early interest in half-Heusler compounds was largely driven by their promising thermoelectric performance \cite{Aliev1990, Quinn2021}, whereas more recent studies have focused on their unusual electronic states and magnetotransport properties \cite{Singh2020}. Their electronic-band structure is highly sensitive to the strength of spin-orbit coupling (SOC) and the choice of constituent elements, providing a convenient route to tune the low-energy electronic structure and magnetic interactions~\cite{Casper2012, Chadov2010, Al-Sawai2010}. Among them, the $RE$PtBi and $RE$PdBi  families ($RE$ = rare earth) have been studied extensively because several members exhibit unusual transport properties associated with low carrier density and strong  SOC ~\cite{Schindler2020, Nakajima2015, Hirschberger2016, Pavlosiuksc, Shekhar2018, Pavlosiuk2020, Chen2020, Chen2021}.
 \par
Magnetic HH compounds show rich transport phenomena due to the interplay between localized ($4f$) moments and itinerant charge carriers. Magnetotransport studies on GdPtBi, TbPtBi, HoPtBi, and ErPtBi have revealed large anomalous Hall effects and negative longitudinal magnetoresistance, which have been attributed to magnetic-field-induced changes in electronic structure ~\cite{Hirschberger2016, Mun2016, Zhu2020, Pavlosiuk2020, Chen2020, Yan2017}.
Earlier experimental studies on half-Heusler materials likewise reported unusual magnetotransport properties, demonstrating that such phenomena were recognized well before the recent interest in topological electronic states \cite{Canfield1991}. In DyPtBi, neutron diffraction and magnetization measurements established a complex canted antiferromagnetic structure accompanied by an unconventional anomalous Hall effect \cite{Zhang2020, Chen2021}. Another closely related compound, DyPdBi, exhibits antiferromagnetic order together with large negative magnetoresistance, anomalous Hall effect and planar Hall effect \cite{Pavlosiuk2019, Zhu2026}. These observations demonstrate that Dy-based HH phases provide a useful platform for studying the interplay between magnetism and charge transport.

\par
Compared with  bismuthides, much less attention has been paid to the corresponding antimonides, despite the fact that they represent an equally large family of compounds. This difference is scientifically important because replacing Bi with Sb reduces the strength of spin-orbit coupling and generally weakens the band inversion responsible for the robust topological states found in several Bi-based compounds. As a result, many Sb-based half-Heuslers are expected to lie close to the boundary between topologically trivial and inverted electronic structures rather than deep inside a topological regime \cite{Al-Sawai2010}. In this regime, relatively small changes in magnetic polarization, lattice parameters, or exchange interactions can significantly modify the low-energy electronic structure.
Recent studies have shown that several Sb-based half-Heusler compounds display unusual transport properties and a strong sensitivity of their electronic structure to magnetic order \cite{Karla1998, Dan2024, Agarwal2025, Agarwal}. 
Consequently, it is not obvious whether the transport response in these compounds is governed primarily by multiband transport, magnetic scattering, field-induced changes in the electronic structure, or a combination of these effects.

\par
DyPtSb provides an opportunity to examine this question. Despite its close relationship to DyPtBi and DyPdBi, the electronic and transport properties of single-crystalline DyPtSb remain largely unexplored. In particular, it is still unclear how the low-carrier electronic structure responds to an applied magnetic field and how these changes manifest themselves in the transport properties. From a theoretical point of view, half-Heusler compounds are expected to lie close to the crossover between narrow-gap semiconducting and band-inverted electronic states, making them particularly sensitive to magnetic polarization \cite{Zhu2023, Ueda2025, Agarwal2026}. Understanding how this sensitivity influences the transport response requires information from complementary experimental probes together with electronic structure calculations.
In this work, we combine magnetization, heat capacity, electrical transport, infrared spectroscopy, and first-principles calculations to investigate the low-energy electronic structure of DyPtSb and its evolution under magnetic field. Our objective is to understand the origin of the unusual magnetotransport response in DyPtSb by examining the relative roles of multiband transport, magnetic scattering, and field-induced changes in the electronic structure. By correlating the transport, optical, and theoretical results, we develop a consistent picture of the low-energy electronic properties of this Sb-based half-Heusler antiferromagnet.


\section{Methods}
\subsection{Experimental details}

Single crystals of DyPtSb were grown using the Bi-flux method. First, a polycrystalline precursor (with 10\% extra Sb to compensate for the loss during melting)  was prepared by arc-melting under the argon atmosphere. The ingot obtained was crushed and mixed with Bi grains in the atomic ratio Dy:Pt:Sb:Bi = 1:1:1:15. The mixture was placed in an alumina crucible, sealed in an evacuated quartz ampoule, heated to 1100 $^{\circ}\text{C}$, and held at this temperature for 48 h to ensure homogenization. Subsequently, the ampoule was slowly cooled to 700 $^{\circ}\text{C}$ at a rate of 2 $^{\circ}\text{C}$ / h, followed by centrifugation to remove excess Bi flux. An optical image of the grown crystals is shown in Fig.~S1(d) of the Supplementary Material~\cite{SuppMat}.

The chemical composition of the crystals was examined using a FEI scanning electron microscope equipped with an EDAX Genesis XM4 spectrometer. The measured composition, Dy:Pt:Sb = 31.3:35:33.7, is close to the nominal stoichiometry. The crystal quality and orientation were checked by Laue x-ray diffraction using a Proto COS diffractometer (see Fig.~S1(b) \cite{SuppMat}).

Magnetization measurements were carried out using a Quantum Design MPMS XL SQUID magnetometer in the temperature range 1.8 - 300~K and magnetic fields up to 7~T. Heat-capacity measurements were performed using the relaxation method in a Quantum Design PPMS equipped with a He$^3$ refrigerator , covering the temperature range from 0.5~K to 300~K. Electrical contacts for transport measurements were prepared on well-oriented crystals with the (001) surface, using silver epoxy and 50-$\mu$m thick silver wires. Electrical resistivity and Hall measurements were performed using the standard four-probe AC technique in a Quantum Design PPMS with a rotator option in magnetic fields up to 9 T and temperatures between 2 and 300 K. The magnetoresistance and Hall resistivity data were symmetrized and antisymmetrized, respectively, in order to remove contributions arising from contact misalignment.

Infrared reflectivity measurements covering a spectral range from 130 to 18000~cm$^{-1}$ (0.02 to 2.23~eV) were performed using a Bruker Vertex 80v Fourier-transform infrared spectrometer coupled to a Hyperion microscope. The polished, non-cleavable \textit{ab}-surface was partially coated with a $\approx 100$\,nm-thick evaporated gold layer to serve as a reference for the reflectivity measurements. Low-temperature measurements were performed using a Lake Shore optical cryostat mounted on an alignment stage. The optical conductivity and loss function were obtained from the reflectivity spectra by Kramers-Kronig analysis using the routines developed by Tanner ~\cite{Tanner2015}. The resulting spectra were further analyzed within the Drude-Lorentz model using the \textit{RefFIT} package ~\cite{Kuzmenko2005}.

\subsection{Computational details}

Band structure calculations were performed with the VASP package \cite{VASP1,VASP2,VASP3}. The generalized gradient approximation (GGA \cite{GGA}) and meta-GGA Tran-Blaha (MBJGGA \cite{MBJ}) exchange-correlation functionals were used. The GGA+$U$ approach (with $U_{eff}$ of 8 eV) was applied to the Dy $4f$-states. Spin-orbit coupling was included. The results are presented for equilibrium lattice parameter obtained via geometry optimization. The plane-wave cutoff was set to 600 eV and the 16$\times$16$\times$16 {\bf k}-point mesh was used.


\section{Experimental results}


    \begin{figure*}[hbt]
		\centering
		\includegraphics[width = 0.8\linewidth]{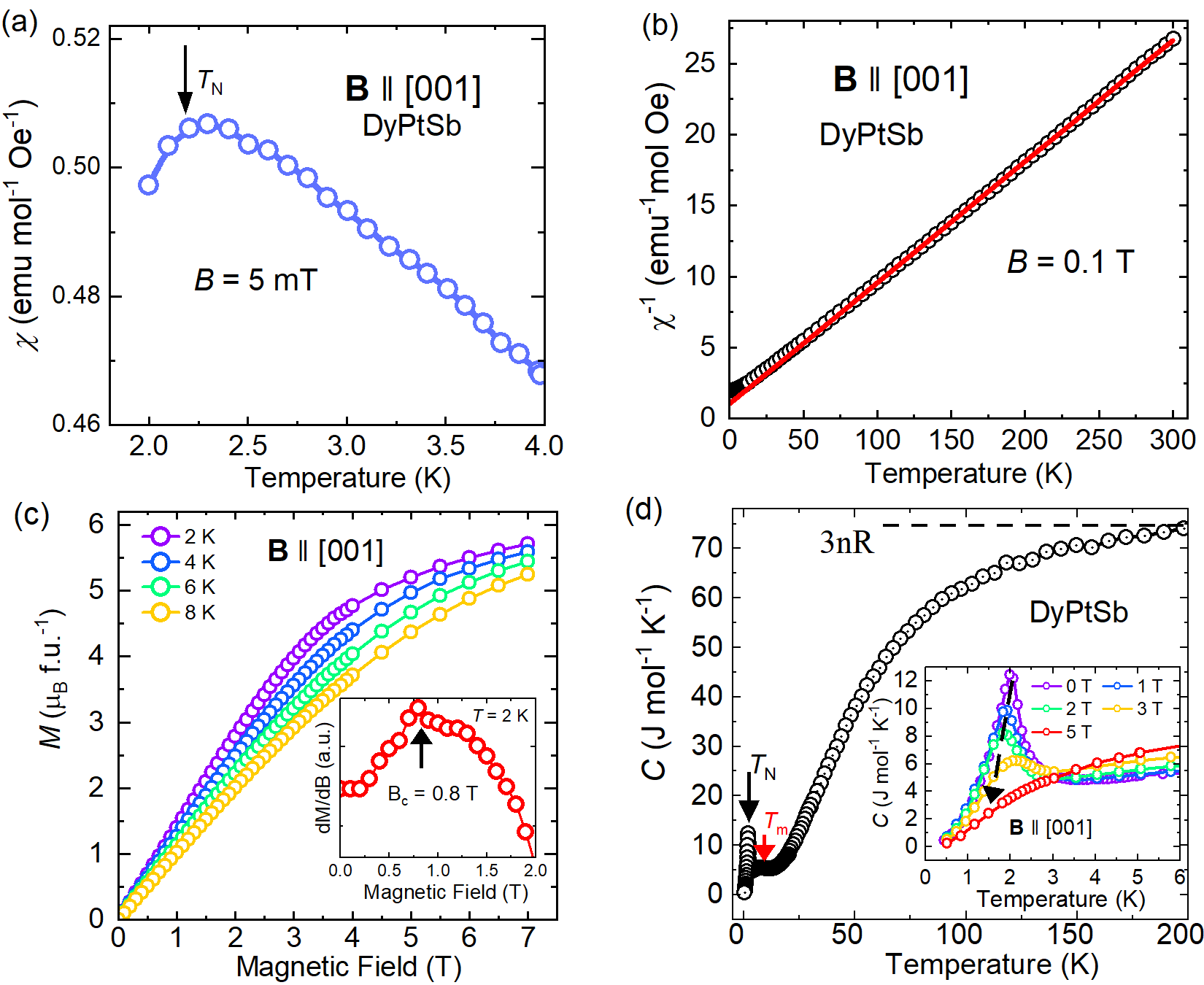}
		\caption {(a) Temperature dependence of the magnetic susceptibility ($\chi$) under 5~mT magnetic field applied along [001] direction. The arrow marks the antiferromagnetic transition at $T_\mathrm{N}$ = 2.2~K.  (b) $\chi^{-1}$ vs $T$ curve measured in $B$ = 0.1 T  
        for DyPtSb. The red line shows the Curie-Weiss fit. (c) Isothermal magnetization ($M(B)$) data collected at different temperatures. The inset shows the $dM/dB$ plot at $T$ = 2~K. A metamagnetic transition is observed at $B_\mathrm{c}$ = 0.8~T. (d) Heat capacity ($C$) as a function of temperature in the range 2 K- 200 K for DyPtSb. The black arrow shows the ordering temperature $T_\mathrm{N}$ = 2.2~K. The red arrow shows the Schottky anomaly maximum at $T_\mathrm{m}$ = 8~K. The inset shows $C$ data in the low-$T$ range under different $B \parallel$ [001] axis.}
		\label{mag}
	\end{figure*}

\subsection{Thermodynamic properties}

Fig.~\ref{mag} summarizes the thermodynamic properties of DyPtSb. The magnetic susceptibility ($\chi(T)$) measured with $\textbf{B}\parallel[001]$ exhibits a clear anomaly at $T_{\mathrm N}\approx 2.2$ K [Fig.~\ref{mag}(a)], indicating the onset of antiferromagnetic (AFM) ordering. The inverse magnetic-susceptibility ($\chi^{-1}(T)$) follows the Curie-Weiss law in the temperature range 100--300 K [Fig.~\ref{mag}(b)], yielding an effective magnetic moment $\mu_{\rm eff}=10.41~\mu_{\rm B}$ and a Curie-Weiss temperature $\theta_{\rm P}=-14$ K. The obtained effective moment is close to the free-ion value of Dy$^{3+}$ ($10.48~\mu_{\rm B}$), while the negative value of $\theta_{\rm P}$ points to predominantly AFM-type exchange interactions in the ground state. Below 100~K, $\chi^{-1}(T)$ slightly deviates from the Curie-Weiss law due to the crystal electric field (CEF) effect. 

The isothermal magnetization (($M(B)$)curves measured at different temperatures are shown in Fig.~\ref{mag}(c). At 2 K, the field derivative, $dM/dB$, reveals a weak anomaly around 0.8~T, indicating the occurrence of a metamagnetic transition, (as highlighted in the inset of Fig.~1(c)). With increasing magnetic field, the magnetization gradually approaches saturation, reaching approximately $6~\mu_{\rm B}$ in 7~T. This value is considerably smaller than 10.48~$\mu_{\rm B}$ free-ion moment of Dy$^{3+}$, indicating a strong influence of CEF on the magnetic ground state.

The temperature dependence of the heat capacity is presented in Fig.~\ref{mag}(d). At high temperatures, the heat capacity approaches the Dulong-Petit limit of $3nR$, where $n=3$ is the number of atoms per formula unit, and $R$ is the universal gas constant. A pronounced $\lambda$-type anomaly is observed at $T_{\mathrm N}$, confirming the bulk nature of the antiferromagnetic transition. In addition, a broad hump centered around 8~K is visible, which can be attributed to a Schottky anomaly arising from the splitting of the Dy $4f$ levels by the CEF. Similar behavior has been reported for other rare-earth-based HH intermetallics \cite{Pavlosiuk2016}.

To investigate the effect of magnetic field on the AFM state, heat-capacity measurements were performed under different applied fields. As shown in the inset of Fig.~\ref{mag}(d), the ordering temperature shifts to lower temperatures with increasing field, and the antiferromagnetic state eventually suppresses above approximately 3~T.

	\begin{figure*}
		\centering
		\includegraphics[width = 0.8\linewidth]{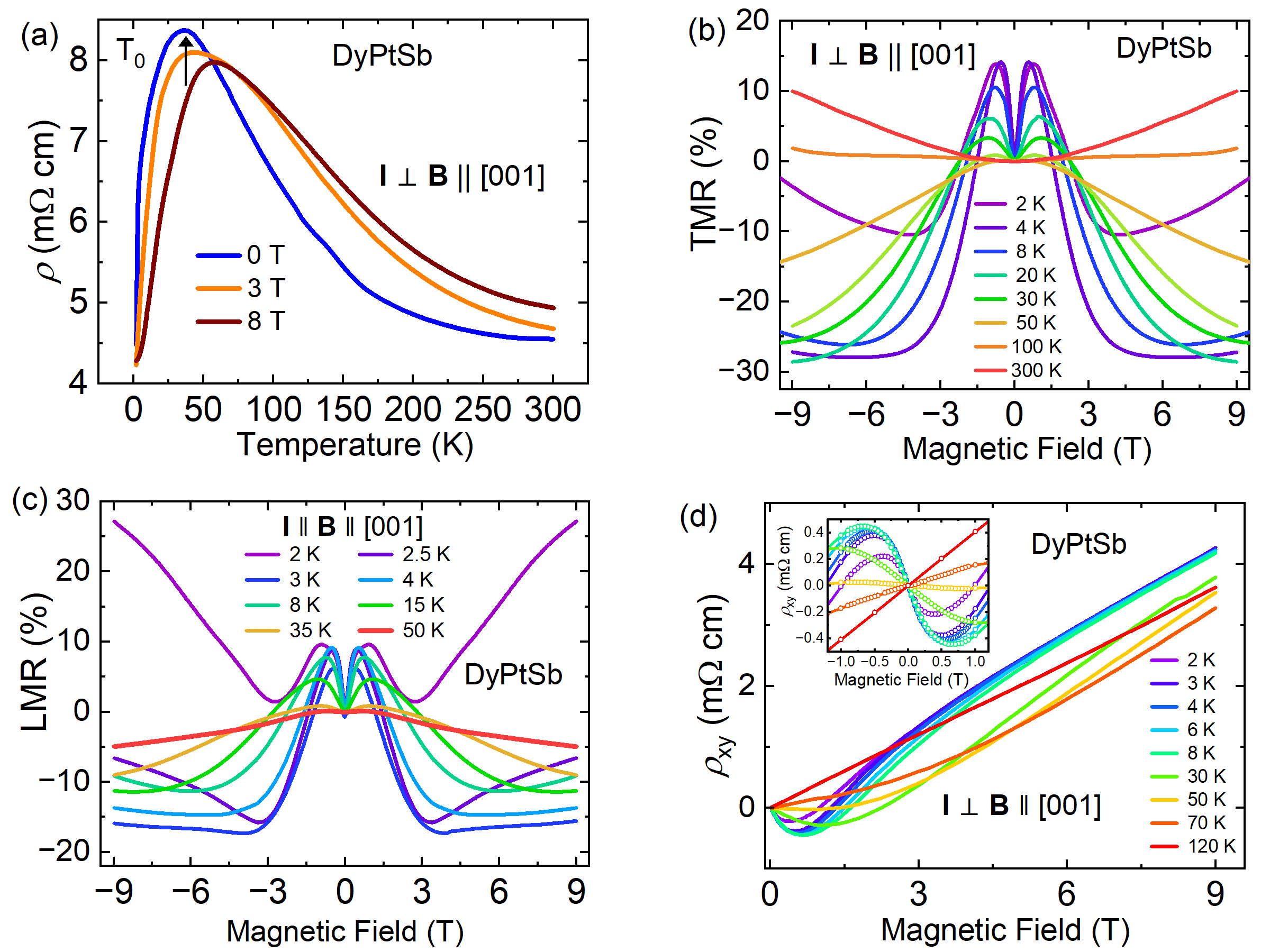}
		
		\caption { (a) The electrical resistivity as a function of temperature at $B$ = 0, 3 T and 8 T for DyPtSb.  Magnetoresistance of single-crystalline DyPtSb measured as a function of $B$ in the temperature range from 2 to 100 K in (b) transverse and (c) longitudinal configuration of magnetic field and electrical current direction.}
		\label{mr}
	\end{figure*}

\subsection{Electrical transport}

Figure~\ref{mr}(a) shows the temperature dependence of the electrical resistivity, $\rho(T)$, measured in zero field and in applied fields of 3~T and 8~T. In zero field, $\rho(T)$, increases upon cooling from room temperature, exhibits a broad maximum around 30 K, and decreases at lower temperatures. Application of magnetic field does not significantly modify the overall shape of $\rho(T)$, although the position of the broad maximum shifts to higher temperatures. Such behavior is commonly observed in low-carrier HH compounds and reflects a crossover between thermally activated carriers at high temperatures and metallic transport associated with small Fermi pockets at low temperatures. The broad Schottky anomaly observed in the heat-capacity data suggests that scattering from crystal-field-split Dy levels may also contribute to the temperature dependence of the resistivity.

The magnetoresistance, defined as
\begin{equation}
MR (\%)=\frac{\rho_{xx}(B)-\rho_{xx}(0)}{\rho_{xx}(0)}\times100\%,
\end{equation}
was measured in both transverse ($\textbf{B}\perp \textbf{I}$) and longitudinal ($\textbf{B}\parallel \textbf{I}$) configurations, and the corresponding results are shown in Figs.~\ref{mr}(b) and \ref{mr}(c), respectively. 

\par
Near the antiferromagnetic ordering temperature, both transverse and longitudinal magnetoresistance initially increase with magnetic field and attain a maximum around 1 T. Upon further increasing the field, the magnetoresistance decreases. Interestingly, this trend changes above approximately 4 T, where the resistivity starts to increase again with the magnetic field. Although the transverse magnetoresistance remains negative up to 9 T, the longitudinal magnetoresistance remains positive throughout the measured field range and reaches nearly 30\% at 9 T.

At temperatures above $T_{\mathrm N}$, both TMR and LMR exhibit a similar overall evolution. Following the initial increase at low fields, the magnetoresistance gradually decreases and becomes negative at higher fields. The magnitude of the negative magnetoresistance decreases with increasing temperature and nearly vanishes at room temperature, where a positive and nonsaturating transverse magnetoresistance characteristic of conventional orbital motion is recovered.

The low-field magnetoconductivity exhibits a cusp-like behavior similar to that reported in several rare-earth HHs and can be attributed to the weak antilocalization effect (WAL). The fitting using the Hikami-Larkin-Nagaoka (HLN) expression are shown in the Supplementary Information [see Fig.~S2~\cite{SuppMat}].

Negative magnetoresistance has been reported in other HH compounds and has been attributed to different mechanisms, including suppression of spin-disorder scattering, chiral anomaly, and magnetic-field-induced modifications of the electronic structure. In DyPtSb, negative magnetoresistance is observed in both transverse and longitudinal configurations with comparable magnitude, indicating that the chiral anomaly is unlikely to be its origin. Moreover, the high-field upturn of the magnetoresistance above about 4 T is somewhat unexpected because spin-disorder scattering should be substantially reduced once the moments become polarized. This behavior suggests a modification of Fermi surface in the AFM state under an applied magnetic field, as previously discussed for other rare-earth-based intermetallics \cite{Dhital2023, Malick2024}. The positive magnetoresistance at high temperatures can be explained by the semiclassical multiband transport.

To further estimate the nature of charge carriers and their concentration, the detailed Hall resistivity, $\rho_{xy}(B)$, measurements were performed at different temperatures in applied magnetic fields between -9~T and 9~T, as shown in Fig.~\ref{mr}(d). At low temperatures, $\rho_{xy}(B)$ exhibits pronounced nonlinearity. The Hall signal is negative in weak magnetic fields and evolves to a positive slope at higher fields. This feature gradually weakens with increasing temperature and becomes nearly linear above 120 K, as shown in the inset of Fig.~\ref{mr}(d). The pronounced nonlinearity of $\rho_{xy}(B)$ at low temperatures points to the presence of multiple carrier types with different mobilities. With increasing temperature, the curvature gradually weakens and the Hall response becomes nearly linear above 120 K, indicating that the contribution from one type of carrier becomes dominant. Such behavior is typical for low carrier concentration HH compounds and suggests a possible temperature evolution of the Fermi surface. 
The Hall conductivity $\sigma_{xy}(B)$ drived from the measured $\rho_{xy}(B)$ at different temperatures was analyzed using the semiclassical Drude model. 
Interestingly, at 2~K, $\sigma_{xy}$ is best described by a three band model consisting of two-hole type pockets and one-electron type pocket.
In contrast, for temperatures ranging from 4-50~K, $\sigma_{xy}$ can be adequately fitted using a two-band model comprising one hole-type and one electron-type pocket. This temperature dependent evolution of the Hall conductivity further corroborates the possible Fermi surface reconstruction in DyPtSb. A detailed analysis of the Hall conductivity is provided in the in Sec.~S3 of the Supplemental Material~\cite{SuppMat}.


	\begin{figure*}[hbt]
		\centering
		\includegraphics[width = \linewidth]{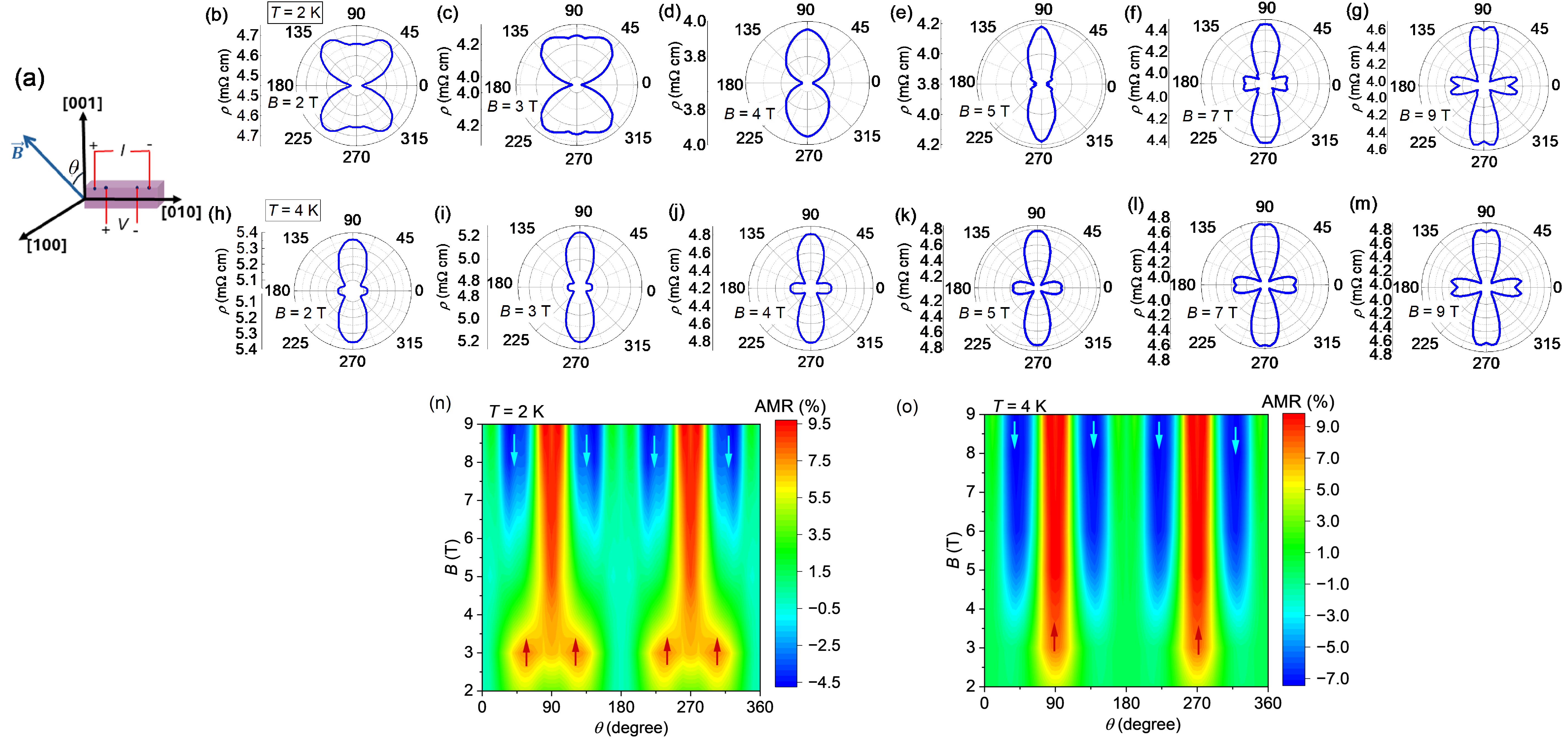}
		\caption {(a) The schematic of experimental configuration such that $I$ is applied along the [010]-axis and $B$ rotating in the (001) plane. Polar plots of the angular variation of resistivity ($\rho(\theta)$) in various applied magnetic fields at $T$ = 2~K (b)-(g) and 4~K (h)-(m), respectively. (n)-(o) B-$\theta$ contour maps of the angular magnetoresistance plotted for the corresponding 2 K and 4 K .}
		\label{amr}
	\end{figure*}
\subsection{Angular magnetoresistance}
Since magnetoresistance exhibits an unexpected recovery above approximately 4 T, we performed angular magnetoresistance ($\rho(\varphi)$) measurements to examine whether this characteristic field scale is accompanied by changes in the anisotropic transport response. Fig.~\ref{amr}(a) shows the measurement geometry, where electric current is applied along the [010] direction while the magnetic field is rotated in the (010) plane. In this measurement configuration, magnetic field remains perpendicular to the direction of current. The angular dependence of the resistivity was measured at 2~K and 4~K for several magnetic fields. At low fields, $\rho(\varphi)$ is dominated by a two-fold symmetry. With  increasing magnetic field, additional features develop gradually, indicating the emergence of higher-order components [see figs~\ref{amr}(b)-~\ref{amr}(m)].
At $T$ = 4~K, $\rho(\varphi)$ exhibits two-fold symmetry up to $B$ = 4~T, beyond which higher-order symmetry becomes dominant as shown in figs~\ref{amr}(h)-~\ref{amr}(m).

\par
To quantify the observed angular dependence, the AMR curves were analyzed using the expression

\begin{equation}
\frac{\Delta\rho}{\rho_0}=C_0+C_2\cos(2\theta+\phi_2)+C_4\cos(4\theta+\phi_4),
\end{equation}

where $C_0$ is a constant offset, $C_2$ and $C_4$ represent the amplitudes of the two-fold and four-fold components, respectively, and $\phi_2$ and $\phi_4$ denote their corresponding phase shifts. The solid lines in Figs.~S4(a) and (b) \cite{SuppMat} show that this expression reproduces the experimental data reasonably well over the entire field range.

The extracted field dependence of the fitting parameters is summarized in Figs.~S4(c) and (d) \cite{SuppMat}. At 2~K, the two-fold component and four-fold component exhibits a pronounced evolution with magnetic field. In particular, both component changes sign around 4 T, indicating a change in the phase of the different symmetry contributions [see Fig.~S4](c) \cite{SuppMat}]. The change in the symmetry of angular magnetoresistance is also evident from the pseudocolor map constructed for 2~K, as shown in Fig.~\ref{amr}(n). Remarkably, this field coincides with the field above which the magnetoresistance starts to follow and upward trend from its maximum magnitude. The recurrence of the same characteristic field scale in both the magnetoresistance and angular magnetoresistance measurements points to an intimate connection between the anisotropic transport properties and the field-dependent evolution of the electronic state. The possible origin of these features will be discussed in the context of the electronic structure calculations presented below. 
Interestingly, at $T$ = 4~K, the four-fold symmetry evolves gradually with increasing magnetic field without undergoing a sign change, remaining positive for all magnetic fields [Figs.~S4(d) \cite{SuppMat}]. The pseudocolor map in Fig.~\ref{amr}(o), constructed from the 4~K data, reveals a crossover from predominantly two-fold symmetry at low magnetic fields ($<$4~T) to a four-fold symmetry at high magnetic fields.
These data show that the higher-order angular components persist at both 2 and 4 K, further supporting the field-dependent evolution of the anisotropic transport response.

\subsection{Optical response and carrier dynamics}

\begin{figure}
	\centering
	\includegraphics[width = 0.85\linewidth]{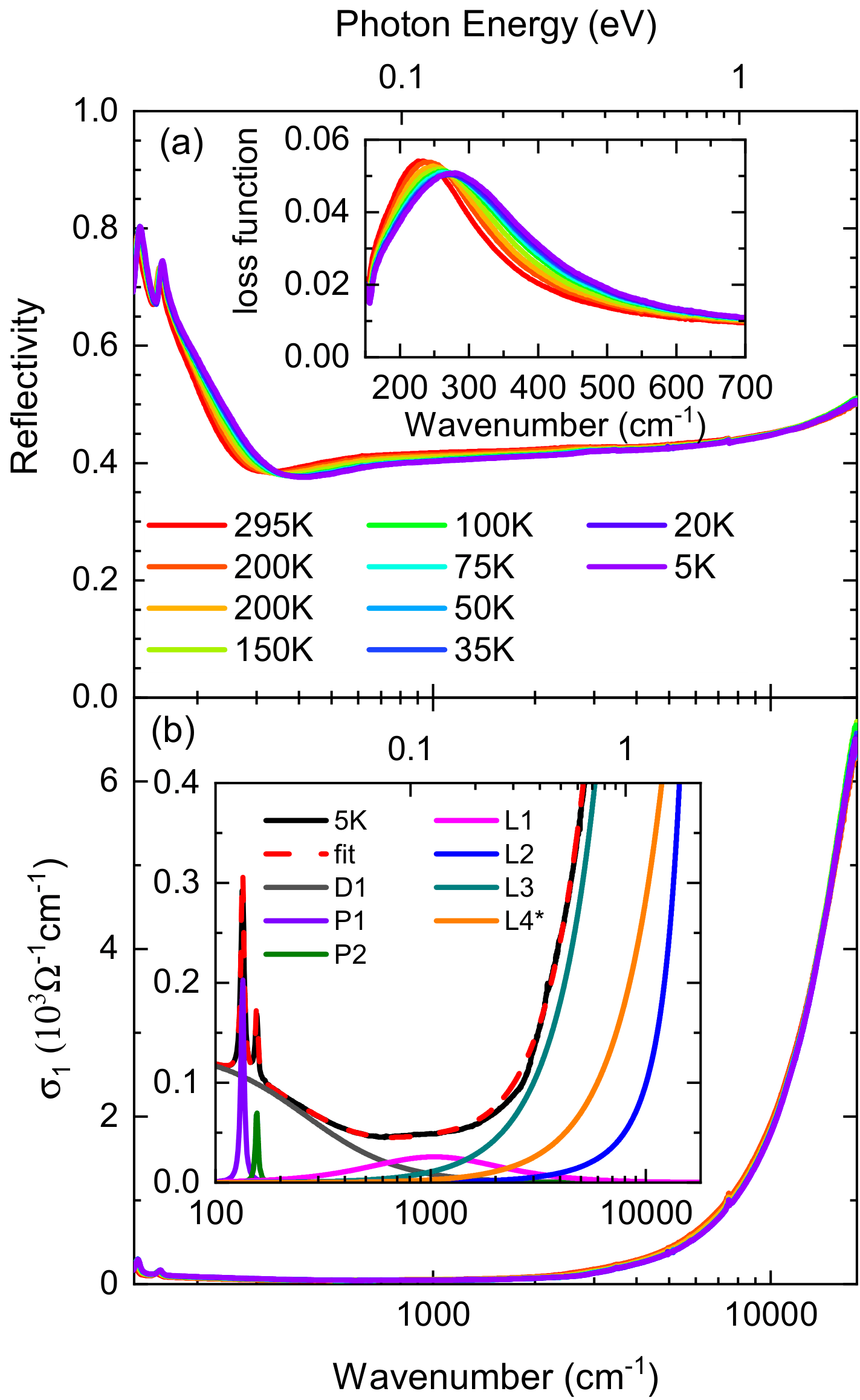}
	\caption {(a) Reflectivity spectra as a function of temperature. Inset: Temperature-dependent loss function.  (b) Real part of the optical conductivity $\sigma_1$ as a function of temperature. Inset: $\sigma_1$ spectrum at 5~K together with Drude-Lorentz fit and the Drude and Lorentz contributions.}
	\label{fig-reflectivity}
\end{figure}

To gain further insight into the low-energy electronic excitations, we carried out infrared reflectivity measurements down to low temperature. Fig.~\ref{fig-reflectivity}(a) shows the reflectivity spectra of DyPtSb at selected temperatures. The plasma edge is clearly visible in the far-infrared (FIR) region, where the reflectivity \textit{R} decreases from approximately 80\,\% to 40\,\% with increasing frequency. Additionally, two phonon modes are observable at around 130 - 150\,cm$^{-1}$, in agreement with the infrared-active phonon modes characteristic for members of the half-Heusler family, such as GdPtBi \cite{Popovic.1990,Huett.2018, Hermet.2013}. Above 400~cm$^{-1}$ ($\approx$\,50~meV) the reflectivity remains relatively flat, with a slight upturn above $\approx$\,8000~cm$^{-1}$ ($\approx$\,1.0~eV). Upon cooling, the plasma edge shifts slighly to higher energies, while the mid-infrared (MIR) reflectivity level decreases slightly. Accordingly, the plasmon peak in the loss function -Im(1/${\hat{\varepsilon}}$), where $\hat{\varepsilon}$ is the complex dielectric function, shifts to higher energy with decreasing temperature [see inset of Fig.~\ref{fig-reflectivity}(a)]. The position of the plasmon peak corresponds to the screened plasma frequency $\omega _{\mathrm{p}}^{\mathrm{scr}}$. The value of $\omega _{\mathrm{p}}^{\mathrm{scr}}$ changes from approximately 230\,cm$^{-1}$ at 295\,K to around 278\,cm$^{-1}$ at 5\,K. This trend, the increase of $\omega _{\mathrm{p}}^{\mathrm{scr}}$ with decreasing temperature, is distinct from that observed in GdPtBi \cite{Huett.2018}.

The corresponding optical conductivity~$\sigma_1$ is shown in Fig.~\ref{fig-reflectivity}(b). In the low-energy range up to approximately 2000\,cm$^{-1}$, $\sigma_1$ remains low and nearly flat, exhibiting two weak phonon modes with minimal temperature dependence. Beyond this range, $\sigma_1$ increases sharply toward the visible spectrum, indicating a prominent electronic transition. To analyze the optical response, we applied the Drude-Lorentz model, with the fitted curve for 5\,K displayed in the inset of Fig.~\ref{fig-reflectivity}(b), highlighting the low-energy region of interest. A single Drude term was included, consistent with previous Hall measurements indicating hole-dominated transport above 50\,K, although the nonlinear Hall response at low temperatures points to multiband dc transport. In addition to the two phonon contributions, three Lorentz oscillators were employed to fit the measured spectra. The L4* oscillator accounts for higher-energy contributions. While L1 is necessary to describe the spectral width in the broad low-energy to MIR region, the pronounced interband transitions in the near-infrared (NIR) and visible range are modeled using the L2 and L3 oscillators.

The optical conductivity $\sigma _1$ of DyPtSb exhibits no apparent power-law behavior in the low-energy range, a characteristic commonly associated with topological materials \cite{Hosur2012,Shao2019, Neubauer2016, Chrosi2020, Xu2016}. For the isostructural GdPtBi, previous studies have reported a nearly linear frequency dependence of $\sigma_1$ between 50 and 800 cm$^{-1}$ at low temperatures, which has been attributed to three-dimensional linear band crossings near the Fermi level \cite{Huett.2018}. These triple-point degeneracies arise from the band-structure, where a doubly degenerate conduction band intersects with a nondegenerate band, eventually leading to a characteristic optical response. In contrast, the optical data of DyPtSb does not provide evidence for a Dirac-like, linear-in-frequency optical conductivity, indicating fundamental differences in its low-energy electronic structure. The absence of such power-law behavior suggests that DyPtSb lacks the three-fold band crossings present in GdPtBi. This conclusion is consistent with the MBJGGA calculations, which yield a narrow-gap, topologically trivial nonmagnetic band structure (please see Sec.~\ref{Theoretical} below). Comparable optical responses, resembling the measured spectra of DyPtSb, have been predicted for related, narrow-gap half-Heusler compounds~\cite{Joshi2019,Mansur2025}. At the same time, the comparison should not be overinterpreted, since the calculated electronic structure is sensitive to the exchange-correlation functional and magnetic polarization. In particular, the GGA and ferromagnetic calculations place DyPtSb close to a band-inversion instability.

\begin{figure}
	\centering
	\includegraphics[width = 0.95\linewidth]{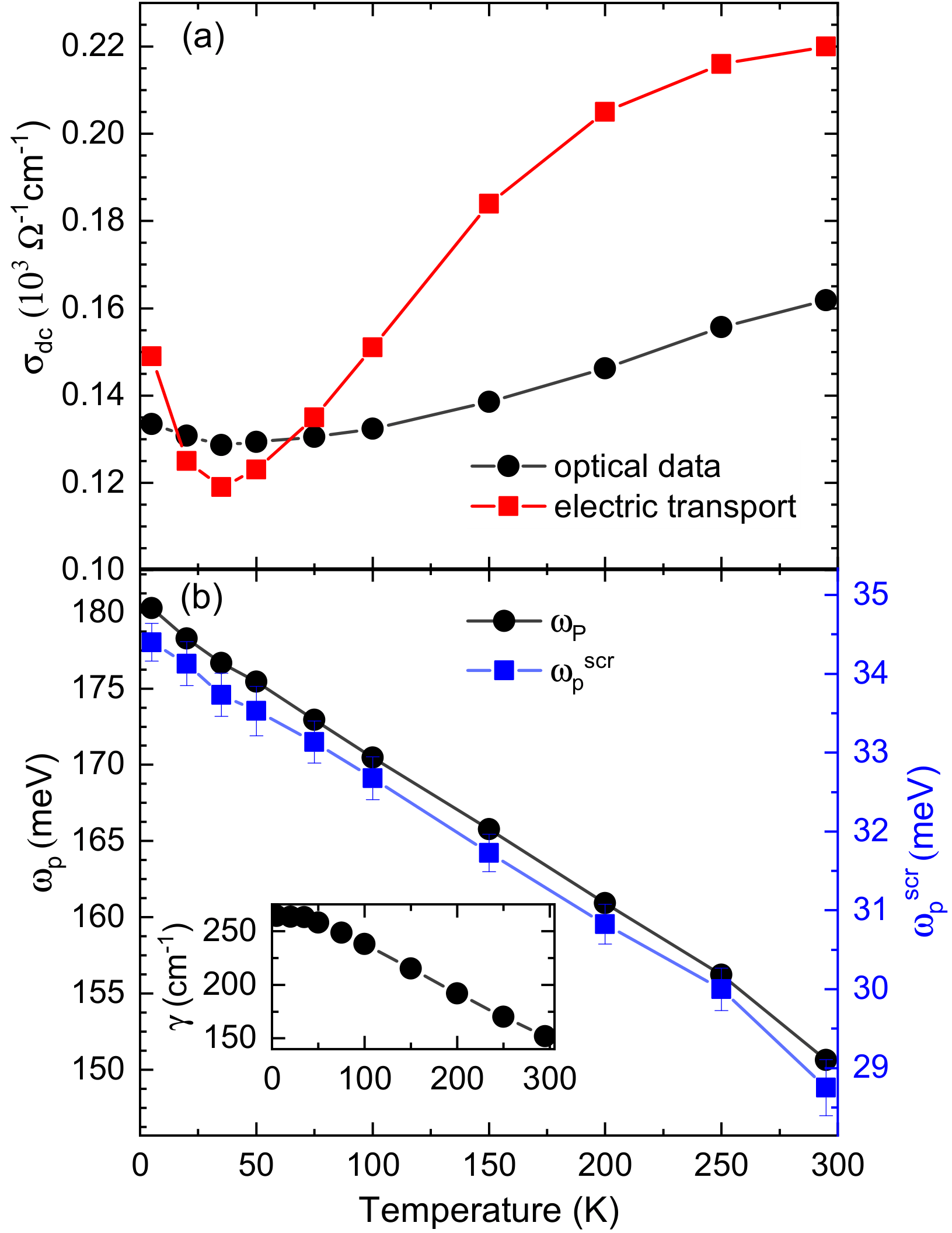}
	\caption {(a) Dc optical conductivity as a function of temperature, as obtained from the optical data and the electric transport results. (b) Plasma frequency $\omega_{\mathrm{p}}$ and screened plasma frequency $\omega_{\mathrm{p}}^{\mathrm{scr}}$ as a function of temperature. Inset: Scattering rate $\gamma$ of the Drude term as a function of temperature.}
	\label{fig-parameters}
\end{figure}
Fig.~\ref{fig-parameters}(a) shows the static conductivity $\sigma_{\mathrm{dc}}$, obtained by both the optical data of the Drude term as well as the electric transport measurements from Fig.~\ref{mr}. The effective values of $\sigma_{\mathrm{dc}}$ have been calculated according to \cite{Fox2001}
\begin{equation}
\sigma _{\mathrm{dc}} = \frac{\omega_{\mathrm{p}}^2\varepsilon_{0}}{\gamma},
\label{DC}
\end{equation}
where $\omega_{\mathrm{p}}$ is the plasma frequency, $\varepsilon_0$ is the vacuum permittivity and $\gamma$ the scattering rate extracted from the optical results. Overall, the temperature dependence and the characteristic minimum of the static conductivity at 35\,K are more pronounced in the transport data, but the overall trend is reproduced by the Drude parameters. Fig.~\ref{fig-parameters}(b) illustrates the temperature evolution of the screened and unscreened plasma frequencies $\omega_{\mathrm{p}}^{\mathrm{scr}}$ and $\omega_{\mathrm{p}}$, which are related according to $\omega_{\mathrm{p}}^{\mathrm{scr}}$=$\omega_{\mathrm{p}}/ \sqrt{\varepsilon_{\infty}}$ with $\varepsilon_{\infty}$ being the dielectric background. The screened plasma frequency $\omega_{\mathrm{p}}^{\mathrm{scr}}$ was obtained from a Lorentz fit of the plasmon peak position in the loss function, depicted in the inset of Fig.\ \ref{fig-reflectivity}(a).
Both $\omega_{\mathrm{p}}^{\mathrm{scr}}$ and $\omega_{\mathrm{p}}$ increase as temperature decreases, consistent with the shift of the reflectivity plasma edge and with a strengthening of the low-energy carrier response. Their absolute values are slightly larger, but of the same order as those reported for GdPtBi~\cite{Huett.2018}, although the temperature evolution differs. Additionally, the scattering rate $\gamma$ [see inset of Fig.~\ref{fig-parameters}(b)] must be considered, as it also increases upon cooling and stabilizes below 35\,K. According to Eq.~\ref{DC}, the combined evolution of $\omega_{\mathrm{p}}$ and $\gamma$ accounts for the characteristic temperature dependence of $\sigma_{\mathrm{dc}}$ and, correspondingly, $\rho$, in agreement with the transport data and with similar behavior reported for HoPdBi~\cite{Pavlosiuk2016}. 

To further analyze the free-carrier response in DyPtSb, we relate the unscreened plasma frequency to the carrier density $n$, the elementary charge $e$ and the optical effective mass $m^*$:

\begin{equation}\omega_{\mathrm{p}} = \sqrt{\frac{ne^2}{\varepsilon_0m^*}}~.
\label{SW}
\end{equation}

In a three-dimensional Dirac or Weyl semimetal ($m^*\propto T$) close to charge neutrality, thermal excitation of electron-hole pairs yields \mbox{$n(T)\propto T^3$~\cite{Liu2017}}. The resulting Drude spectral weight is therefore expected to follow $W_{\mathrm{D}}\propto\omega_{\mathrm{p}}^2\propto T^2$~\cite{Ashby2014,Tabert12016,Tabert22016}, as experimentally observed for the well known Dirac semimetal Cd$_3$As$_2$~\cite{Chrosi2020} and the Weyl semimetal TaAs~\cite{Xu2016}. In contrast, DyPtSb does not exhibit this characteristic Dirac/Weyl-semimetal scaling, since $\omega_{\mathrm{p}}$ {\it decreases} upon warming. The Hall data provide a consistent picture of the dc transport properties [see Fig.~S3~\cite{SuppMat}]. The apparent carrier densities are of order $10^{18}$~cm$^{-3}$, the mobilities are of order $10^3$~cm$^2$V$^{-1}$s$^{-1}$ and the nonlinear Hall response points to multiband transport. Although Dirac-like contributions cannot be excluded, since multiband transport, a shifting chemical potential, band nonlinearities, and a temperature-dependent optical mass may renormalize the apparent Drude weight~\cite{Rodionov2015}, the absence of a Dirac-like optical power law, the opposite trend of $\omega_{\mathrm{p}}$, and the multiband Hall response argue against a dominant massless-Dirac contribution. Therefore, DyPtSb is better described in terms of a low-carrier, narrow-gap semimetal or semiconductor-like state, consistent with theoretical optical results for Li- and Sb-based half-Heusler compounds~\cite{Joshi2019,Mansur2025} and with the electronic structure calculations in Sec.~\ref{Theoretical}. The latter indicate small near-$E_F$ band features and a strong sensitivity to magnetic polarization, in line with the magnetotransport evidence for field-induced changes of the electronic structure.

\section{ Theoretical calculations} \label{Theoretical}

\begin{figure}[t]
    \centering
    \includegraphics[width=\linewidth]{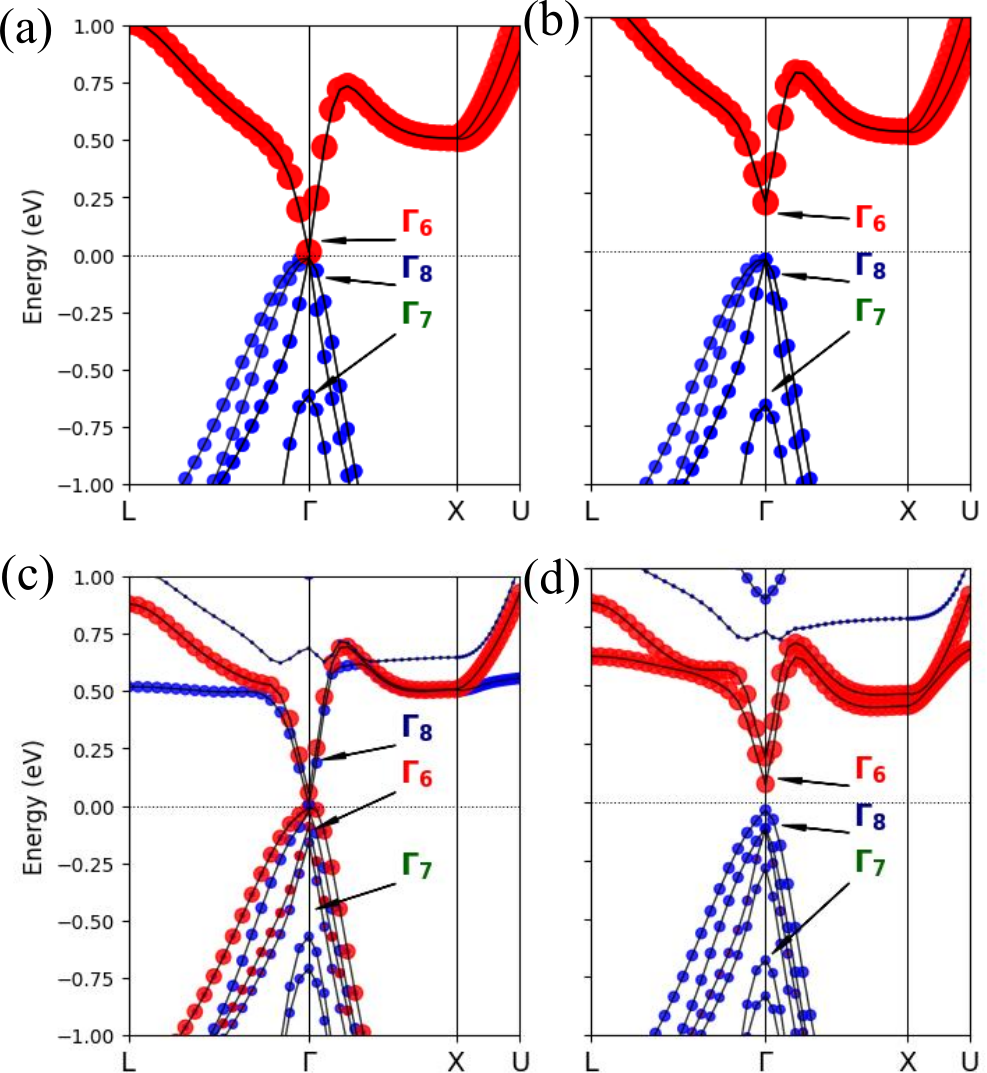}
    \caption{Band structures for (a-b) nonmagnetic and (c-d) ferromagnetic phases of DyPtSb calculated with MBJGGA/MBJGGA+$U$ for (a, c) the equilibrium  and (b, d) reduced by 1\% cubic lattice parameter. The red and blue dots indicate the $s$- and $p$-type character of bands, respectively.} 
    \label{fig:BAND}
\end{figure}

To further understand the magnetotransport behavior of DyPtSb, we performed first-principles band-structure calculations using the GGA and MBJGGA exchange-correlation functionals. The MBJGGA-derived band structure for the non-magnetic phase (NMO) of DyPtSb, presented in Fig. \ref{fig:BAND} (a), suggests that this compound is a semiconductor with a very narrow band-gap of 27 meV. A topologically trivial band order is predicted (the $s$-type $\Gamma_6$ states are located above the $p$-type $\Gamma_8$ bands), similarly to the recent findings for LuPtSb \cite{Al-Sawai2010}.
A characteristic shape of the conduction band minimum (CBM), formed by ideally linear bands, suggests a very small effective mass of carriers in DyPtSb in the $n$-type regime.
The effect of SOC on the electronic structure (e.g. the $p$-type bands in the $L$-$\Gamma$ line) is very strong in Pt-based half-Heusler compounds. The splitoff band ($\Gamma_7$) in DyPtSb is located 0.6 eV below the heavy-hole bands ($\Gamma_8$) and is comparable to that reported for ScPtSb \cite{Winiarski2018}. 
Reduction of the cubic lattice parameter by 1\% leads to a wider band-gap of 0.25 eV, as shown in Fig. \ref{fig:BAND} (b).
It is worth recalling that the electronic structure of HH systems is strongly dependent on the exchange-correlation functional used \cite{Al-Sawai2010, Feng2010}. The GGA-derived results (see Fig.~S7(a) \cite{SuppMat}) indicate DyPtSb as a zero band-gap system with the Fermi level ($E_F$) at the Dirac point. In this case, a pronounced inversion of the band gap is revealed, which is a characteristic feature commonly associated with topological insulators. A lattice parameter reduced by 1\% results in the topologically trivial band order in the GGA-derived band structure resembling the MBJGGA one (see Fig.~S7(b)~\cite{SuppMat}).

\begin{figure}[t]
    \centering
    \includegraphics[width=\linewidth]{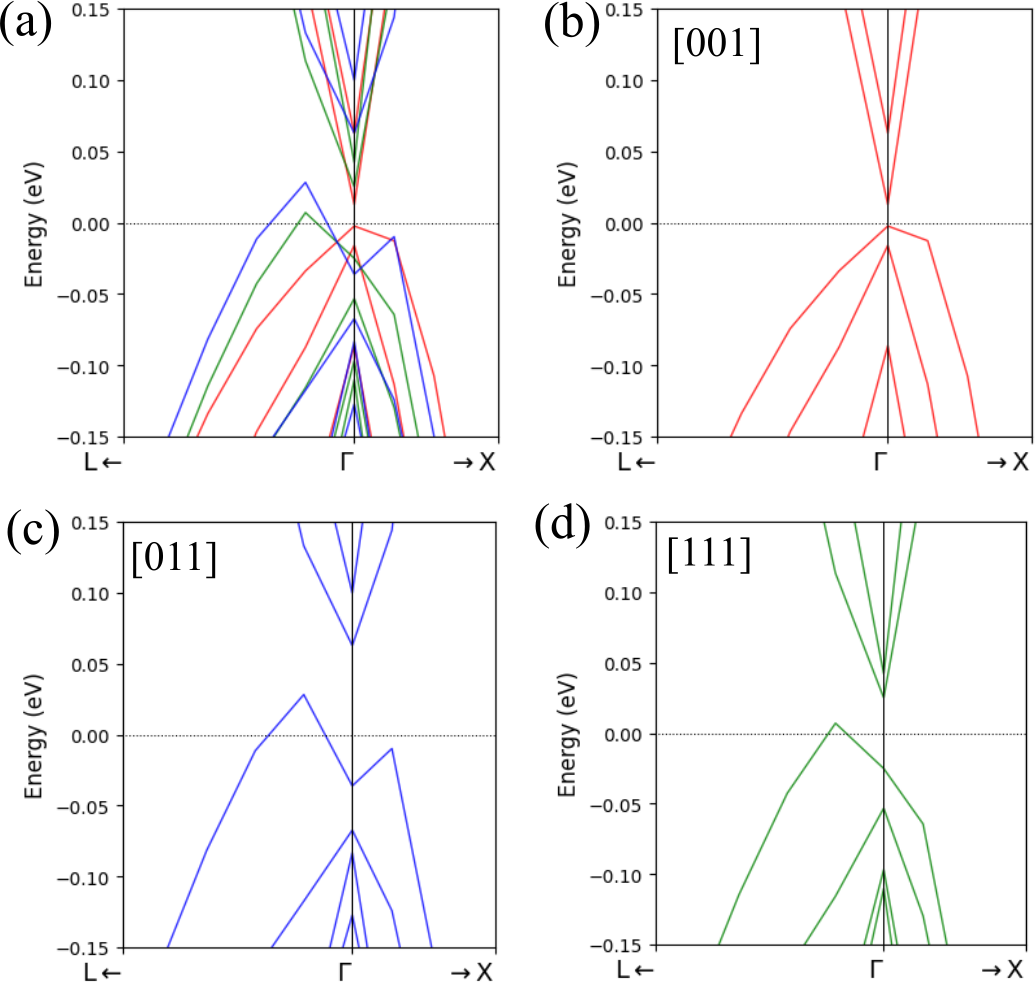}
    \caption{Calculated Band structures (MBJGGA+$U$) for the ferromagnetic phase of DyPtSb with magnetization directions (a) [001] (red), [111] (green), [011] (blue), (b) [001], (c) [011], and (d) [111].} 
    \label{fig:BAND_FM}
\end{figure}

As seen in Fig.~\ref{fig:BAND}(c), the effect of the MBJ potential on the electronic structure of the ferromagnetic (FM) phase of DyPtSb is rather intriguing. The inversion of the $\Gamma_6$ and $\Gamma_8$ bands is partially preserved, while the Dirac point at $E_F$ is lifted, resulting in a gap of about 15 meV. Thus, the system appears to lie close to the boundary between topologically nontrivial and trivial states. In contrast, the GGA-derived results suggest a complete band inversion [Fig.~S7(c)~\cite{SuppMat}], although this picture is further modified under pressure [Fig.~S7(d)~\cite{SuppMat}]. The MBJGGA results under pressure, shown in Fig.~\ref{fig:BAND}(d), resemble a topologically trivial band order with a band gap of approximately 0.11 eV. In all cases considered, the FM phase of DyPtSb exhibits a pronounced splitting of the valence bands in the vicinity of the $\Gamma$ point, which is particularly interesting considering the intrinsically $p$-type nature of HH antimonides.

The interplay between electronic topology and magnetism has attracted considerable attention in recent years~\cite{Tokura2019}. The complex unit cell of HH compounds provides a favorable environment for such effects, since the $p$-type bands originating from Sb ions coexist with the internal magnetic field associated with the localized Dy $4f$ moments. As presented in Fig.~\ref{fig:BAND_FM}(a), different directions of magnetization lead to a pronounced evolution of the valence-band maximum as well as shifts in the position of $E_F$. A comparison of the valence-band structure for the [001], [011], and [111] directions [Figs.~\ref{fig:BAND_FM}(b)-(d)] reveals a strong anisotropy of the electronic bands, which can account for the observed transport anisotropy.

The pronounced anisotropy of the calculated electronic structure provides a possible explanation for the field-dependent evolution observed in the angular magnetoresistance measurements. In particular, the coexistence of two-fold and four-fold symmetry components and the sign reversal of the four-fold contribution around 4 T suggest that the underlying electronic states are strongly modified in the spin-polarized regime. Since the same characteristic field scale also marks the recovery of positive magnetoresistance, these observations point to a close connection between the anisotropic transport properties and the evolution of the electronic structure under applied magnetic field. The present calculations indicate that changes in the band anisotropy and the associated Fermi surface topology may play an important role in this behavior. Although a detailed description of the Fermi surface evolution under magnetic field is beyond the scope of the present work, the calculations suggest that relatively small changes in the electronic structure may have a pronounced influence on the anisotropic transport properties.

\begin{figure}
    \centering
    \includegraphics[width=\linewidth]{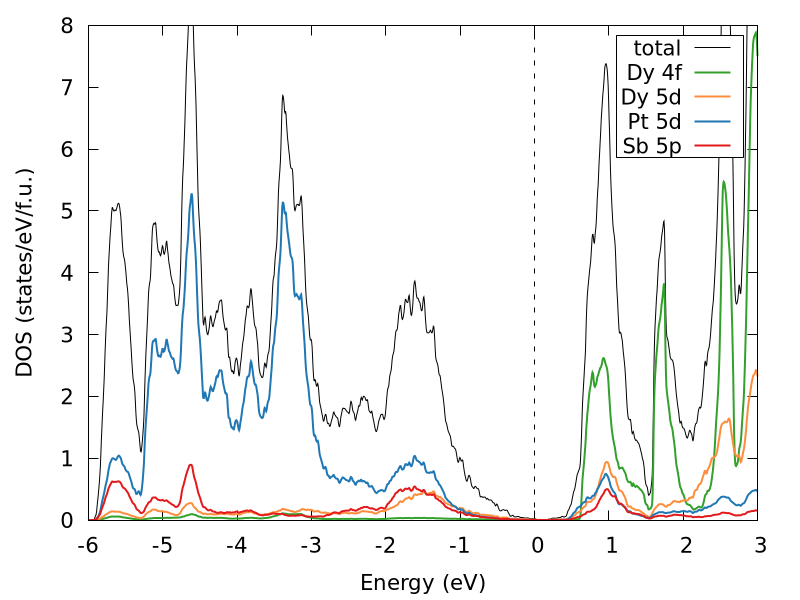}
    \caption{Calculated total and partial density of states (DOS) calculated (MBJGGA+$U$) for the FM phase of DyPtSb.}
    \label{fig:DOS}
\end{figure}

The overall shape of the total density of states (DOS) calculated within MBJGGA+$U$ for FM DyPtSb, shown in Fig.~\ref{fig:DOS}, is semiconductor-like. The very small DOS in the vicinity of $E_F$ reflects the nearly linear bands close to the Fermi level (see Fig.~\ref{fig:BAND}). The broad peak located about 1.5 eV below $E_F$ originates mainly from Pt $5d$ and Dy $5d$ states hybridized with Sb $5p$ orbitals. The sharp peak above the conduction-band minimum is dominated by Dy $4f$ states. Although the position of these states depends on the value of $U_{\mathrm{eff}}$ used in the calculations, smaller values of $U_{\mathrm{eff}}$ are insufficient to shift the Dy $4f$ states away from the Fermi level. In contrast, the contributions from Dy/Pt $5d$ and Sb $5p$ states, which are equally important for the formation of the conduction-band minimum, remain essentially unaffected by $U_{\mathrm{eff}}$.

The overall DOS obtained from the calculations is consistent with the optical conductivity measurements. In particular, the absence of a broad linear frequency dependence in $\sigma_1(\omega)$ and the low density of states near $E_F$ indicate that the low-energy excitations in DyPtSb are markedly different from those reported for Dirac-like half-Heusler compounds~\cite{Huett.2018} and are consistent with the low-carrier narrow gap semiconducting behavior inferred from transport measurements.

Overall, the calculations provide a consistent framework for understanding the transport anisotropy and the field-dependent evolution observed experimentally, highlighting the close interplay between magnetism and the low-energy electronic structure in DyPtSb.

\section{Discussion and Conclusion}
The transport behavior of DyPtSb cannot be understood from any single measurement alone. Hall measurements, magnetoresistance, angular magnetoresistance, optical spectroscopy, and electronic structure calculations each probe different aspects of the material, but together they provide a coherent picture of its electronic properties. This is particularly relevant because similar transport anomalies in rare-earth half-Heusler compounds have been attributed to different microscopic mechanisms, including multiband transport \cite{Schindler2020, Pavlosiuk2020, Agarwal2025}, magnetic scattering \cite{Chen2021}, and field-induced changes in the electronic structure \cite{Zhang2020, Suzuki2016, Ueda2025}. The combined results presented here allow us to assess the relative importance of these mechanisms in DyPtSb.
The nonlinear Hall response below about 100 K clearly shows that both electron- and hole-like carriers participate in the electrical transport. Our analysis further indicates that multiple carrier pockets contribute to the low-temperature transport, confirming the multiband nature of DyPtSb. 
While this naturally explains the nonlinear Hall effect, it does not by itself account for all of the magnetotransport behavior. An additional feature appears near 4 T in the AFM state, where the magnitude of the negative magnetoresistance begins to decrease and the angular magnetoresistance changes its symmetry. The fact that the same characteristic field appears in two independent transport measurements suggests that another mechanism likely the reconstruction of Fermi surface becomes important in this field range. Although the present calculations do not explicitly follow the evolution of the Fermi surface with magnetic field, they show that the bands near the Fermi level are highly sensitive to magnetic polarization and to the direction of magnetization. Such changes would naturally affect the carrier velocities and scattering processes and, consequently, the transport response \cite{Ueda2025}. 
The present results also help to clarify the role of topology in DyPtSb. Much of the recent interest in rare-earth half-Heusler compounds has been driven by the discovery of band inversion and topological electronic states in several Bi-based systems. DyPtSb appears to lie in a somewhat different regime. The optical conductivity does not show the nearly linear frequency dependence expected for well-developed Dirac-like carriers, and the temperature dependence of the plasma frequency is likewise inconsistent with the behavior reported for Dirac or Weyl semimetals. These observations are in good agreement with the MBJGGA calculations, which predict a narrow-gap electronic structure with trivial band ordering. At the same time, the GGA calculations place DyPtSb close to a band-inversion instability. Rather than identifying DyPtSb as a topological semimetal, the present results suggest that it lies close to the boundary between trivial and inverted electronic structures, where relatively small changes in magnetic polarization can noticeably influence the bands near the Fermi level.

In summary, we have investigated the magnetic, transport, optical, and electronic properties of single-crystalline DyPtSb by combining magnetization, heat capacity, electrical transport, infrared spectroscopy, and first-principles calculations. DyPtSb orders antiferromagnetically below $T_{\mathrm N}\approx2.2$ K and exhibits low-carrier multiband transport. Hall measurements reveal multiple carrier contributions, while the magnetoresistance and angular magnetoresistance identify a common characteristic field near 4 T. Together with the optical spectroscopy and electronic structure calculations, these observations show that the transport properties of DyPtSb are governed by the combined influence of multiband conduction and magnetic-field-induced evolution of the electronic states. More broadly, the present work shows that Sb-based half-Heusler compounds provide an interesting regime in which relatively small changes in magnetic polarization can strongly influence the electronic states close to the Fermi level, offering a useful platform for exploring magnetotransport beyond the extensively studied Bi-based systems.

\section*{Acknowledgment}
The above work is supported by National Science Centre (NCN, Poland) under Projects No. 2021/40/Q/ST5/00066 (S.C., A.A., O.P., P.W., and D.K.).
Calculations for this work were performed at Wroclaw Center for Networking and Supercomputing (Project No. 158). C.A.K. acknowledges financial support by the Deutsche Forschungsgemeinschaft (DFG), Germany, through Grants No. KU 1432/13-2 and No. TRR 360 – 492547816 (subproject A1).

\newpage

\onecolumngrid
\begin{center}
\textbf{\Large {Supplementary Information}}\\[.2cm]  
\end{center}

\onecolumngrid
\setcounter{equation}{0}
\renewcommand{\theequation}{Eq.\arabic{equation}}
\setcounter{figure}{0}
\renewcommand{\thefigure}{S\arabic{figure}}
\setcounter{section}{0}
\renewcommand{\thesection}{S\arabic{section}}
\setcounter{table}{0}
\renewcommand{\thetable}{T\arabic{table}}
\setcounter{page}{1}

\begin{figure}[h!]
    \centering
    \includegraphics[width=0.8\linewidth]{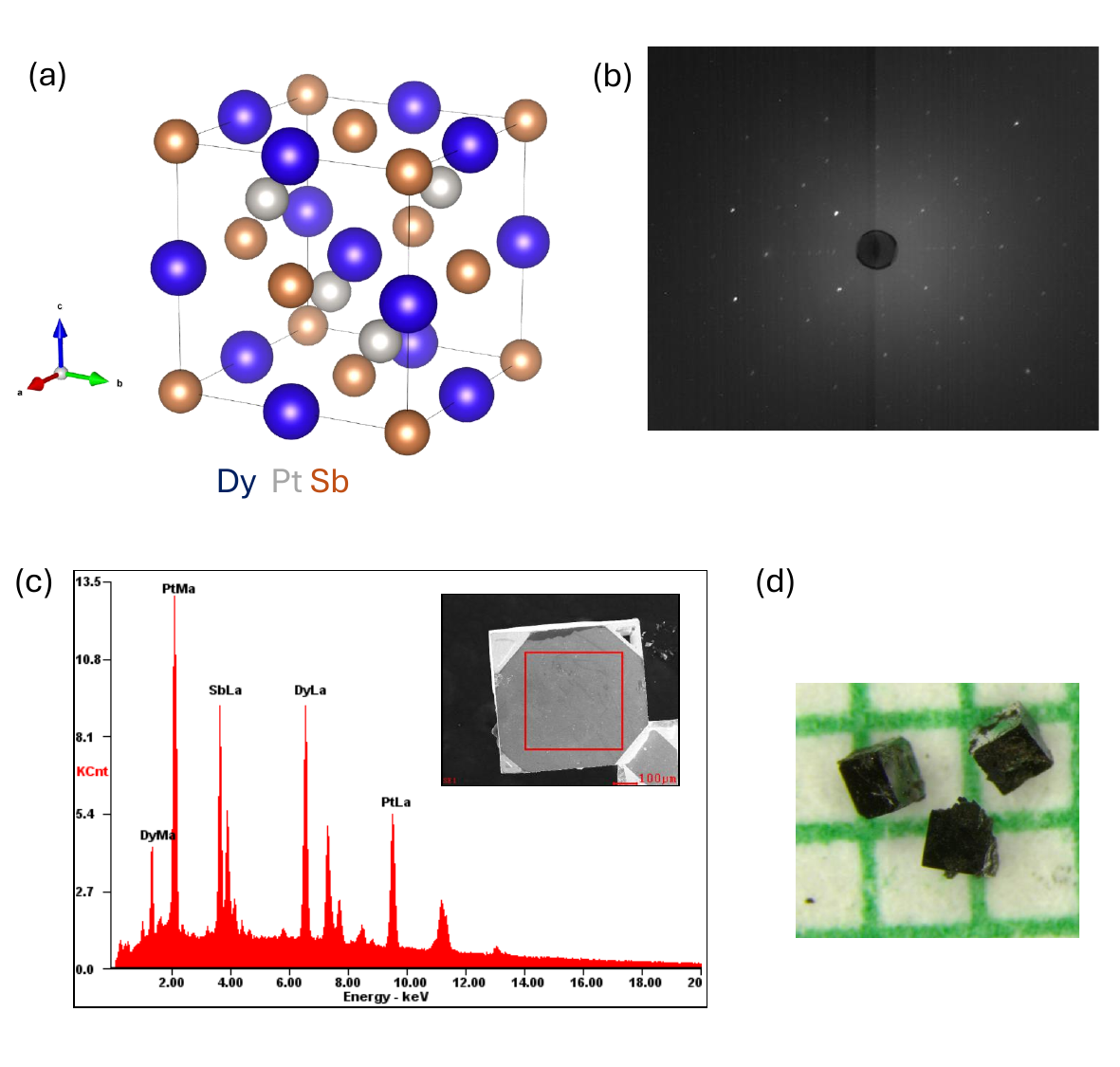}
    \caption{ Fig.S1 (a) Model of the crystal structure of DyPtSb drawn. (b) Laue diffraction pattern collected along [001] crystallographic direction. (c) The EDS spectra of DyPtSb.  Inset: SEM image of the crystal. (d) Optical image of the crystal on graph paper on the scale of 1 mm $\times$ 1 mm. The upper face is the (100) plane. }
    \label{fig:edx}
\end{figure}

In this Supporting Information, we present additional results:
\begin{itemize}
\item Sec.~\ref{sec.crystal} Structural Characterization.
\item ~~~~~~Fig.~\ref{fig:edx} EDS report, optical image \& Laue diffraction pattern
\item Sec.~\ref{sec.WAL} Weak antilocalization
\item ~~~~~~Fig.~\ref{fig:wal} The WAL effect.
\item Sec.~\ref{sec.Hall} Hall resistivity 
\item ~~~~~~Fig.~\ref{fig:twoband} Two band model fitting.
\item Sec.~\ref{sec.amr} Angular variation of resistivity.
\item ~~~~~~Fig.~\ref{fig:out} The angular variation of $\rho$ with $I \parallel$ [100] and $B$ rotates in (100) plane.
\item ~~~~~~Fig.~\ref{fig:plane} The angular variation of $\rho$ with $I \parallel$ [100] and $B$ rotates in (010) plane.
\item Sec.~\ref{sec.ocd} Optical conductivity
\item ~~~~~~Fig.~\ref{fig:oc} Real part of optical conductivity and density of states 
\item Sec.~\ref{sec.dft} Fermi surfaces.
\item ~~~~~~Fig.~\ref{fig:BAND_GGA} GGA band plots for nonmagnetic and ferromagnetic phases of DyPtSb drawn for equilibrium and reduced unit cell volumes.
\end{itemize}

\newpage
\section{Structural Characterization}
\label{sec.crystal}

\newpage
\section{Weak antilocalization}
\label{sec.WAL}
The Hikami-Larkin-Nagoaka (HLN) model is employed to explain this low-field behavior, as previously discussed for other rare-earth-containing HH alloys \cite{Pavlosiuk2016, Dan2024}. According to this model, the change in electrical conductivity ($\Delta \sigma$) is given by the following formula:
    \begin{equation}
       \Delta\sigma = \alpha\frac{e^2}{2\pi^2\hbar}\left[\Psi\left(\frac{1}{2}+\frac{\hbar}{4eL{_\phi^2}B}\right)-\ln\left(\frac{\hbar}{4eL_{\phi}^2B}\right)\right]
    \label{HLN}
    \end{equation}
\noindent where the prefactor $\alpha$ reperesents the number of active conduction channels, $\Psi$ is digamma function and $L_\mathrm{\phi}$ is phase coherence length.

\begin{figure}[h!]
    \centering
    \includegraphics[width=0.5\linewidth]{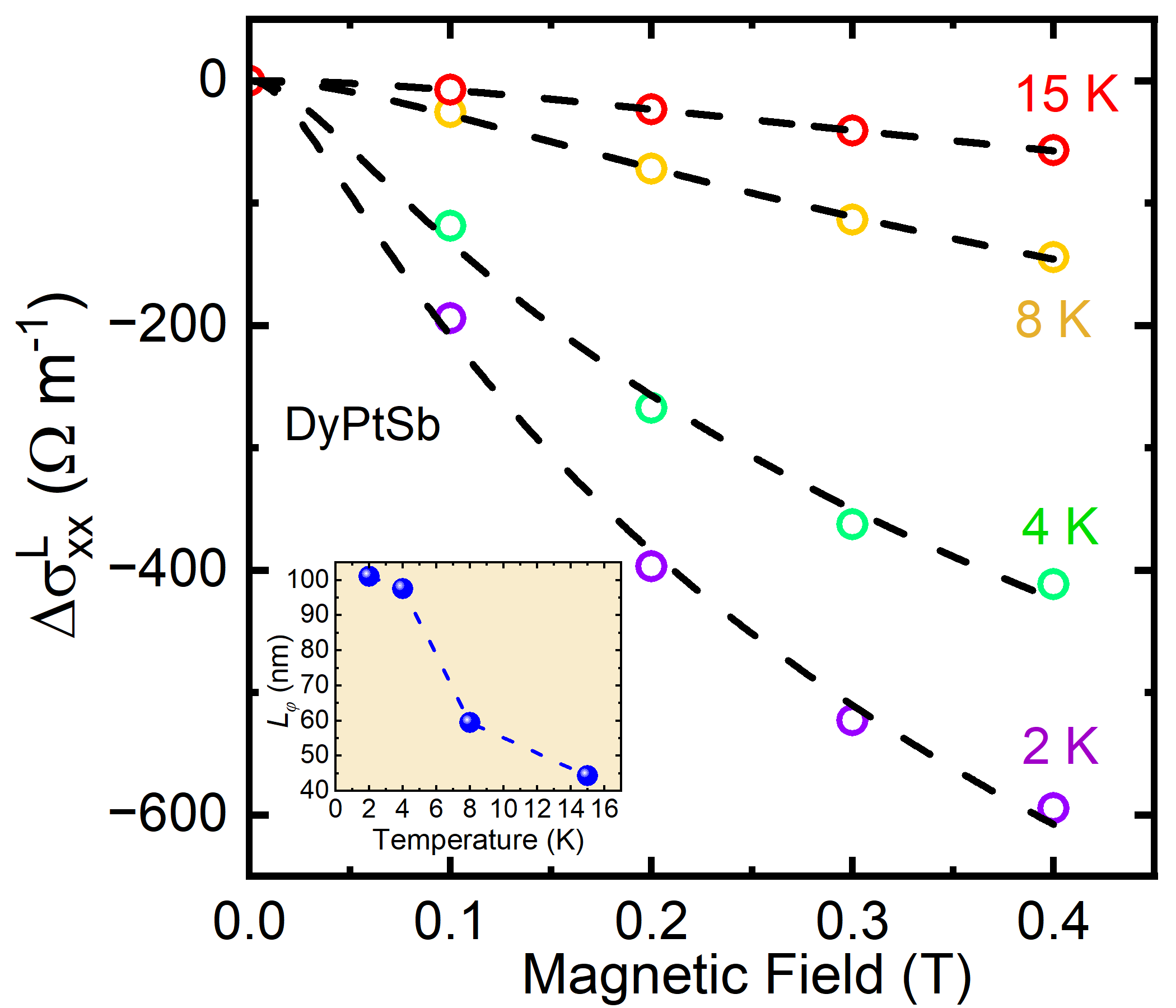}
    \caption{(a) $\Delta \sigma_\mathrm{xx}^L$ at different temperatures. The dashed lines correspond to the HLN fit. Inset shows the variation of $L_{\phi}$ with temperature.}
    \label{fig:wal}
\end{figure}

The fitting of the longitudinal conductivity ($\Delta \sigma_{xx}^L$) at different temperatures in low magnetic fields ($B <$ 0.5~T) is shown in Fig.~\ref{fig:wal}. The prefactor $\alpha$ comes in the order of $10^6$, consistent with the value reported for other bulk materials. Such a large magnitude of $\alpha$  has been attributed to contributions from bulk conduction channels. The value of $L_\mathrm{\phi}$ decreases with $T$, as shown in the inset of Fig.~\ref{fig:wal}, indicating the progressive suppression of this effect with temperature. 

\newpage
\section{Hall conductivity}
\begin{figure}[hbt]
		\centering
		\includegraphics[width = \linewidth]{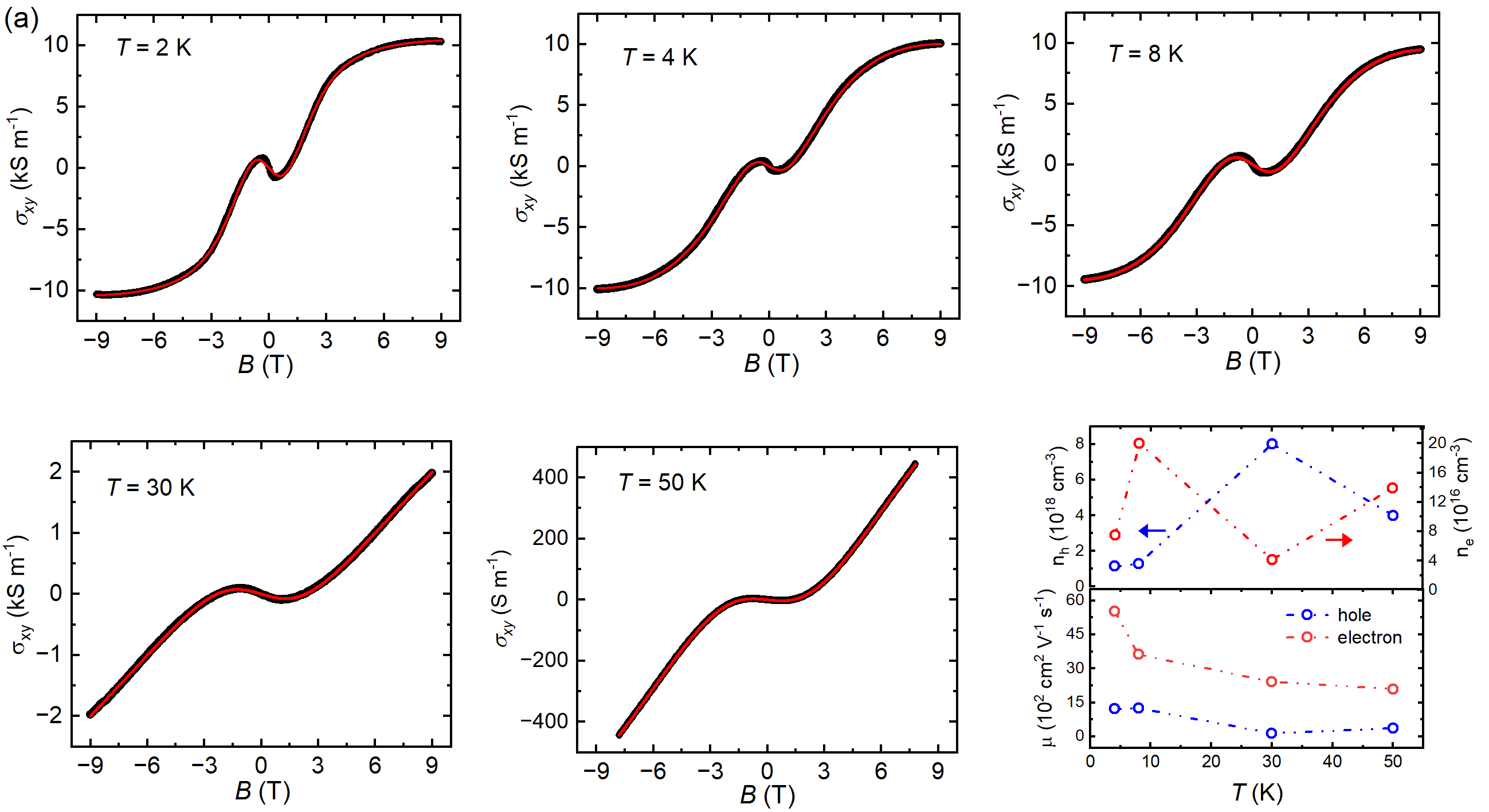}
		\caption {(a)-(e) The fitting of Hall conductivity at different temperatures using semiclassical Drude model and (f) The variation of carrier concentration and mobilities with temperature. Here $n_\mathrm{h}$ ($n_\mathrm{e}$) and $\mu_\mathrm{h}$ ($\mu_\mathrm{e}$) are the hole (electron) concentration and hole (electron) mobility, respectively.}
		\label{fig:twoband}
	\end{figure}

\begin{figure}[h!]
    \centering
    \includegraphics[width=\linewidth]{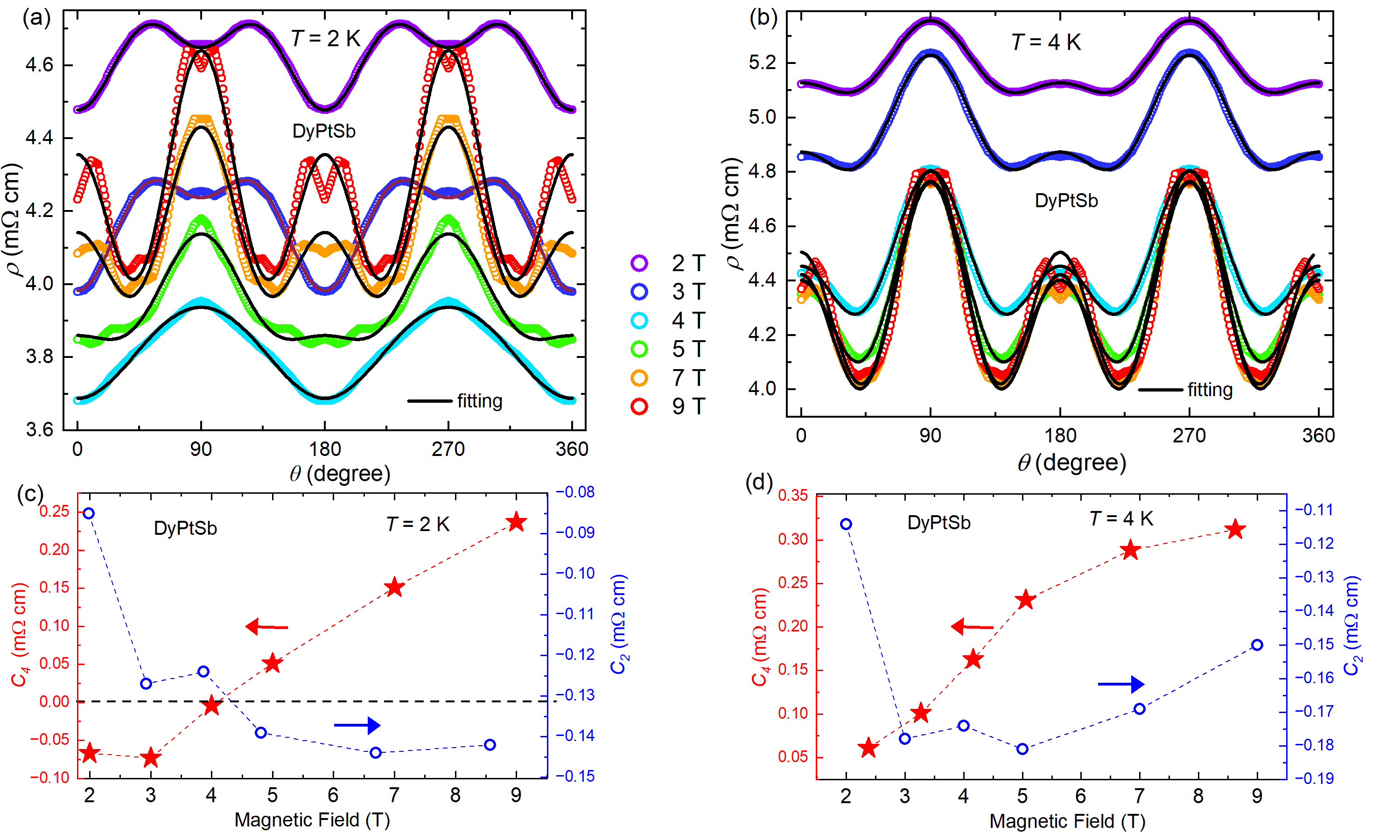}
    \caption{The cartesian plot of field angular variation of electrical resistivity in different applied magnetic fields at (a) 2~K and (b) 4~K. The black solid lines represent the  fits of the experimental data, as described in the main text. (c) and (d) The field-variation of two-fold symmetry  ($C_2$) and four-fold symmetry ($C_4$) components at 2~K and 4~K.}
    \label{fig:out}
\end{figure}

\begin{figure*}[h!]
    \centering
    \includegraphics[width=\linewidth]{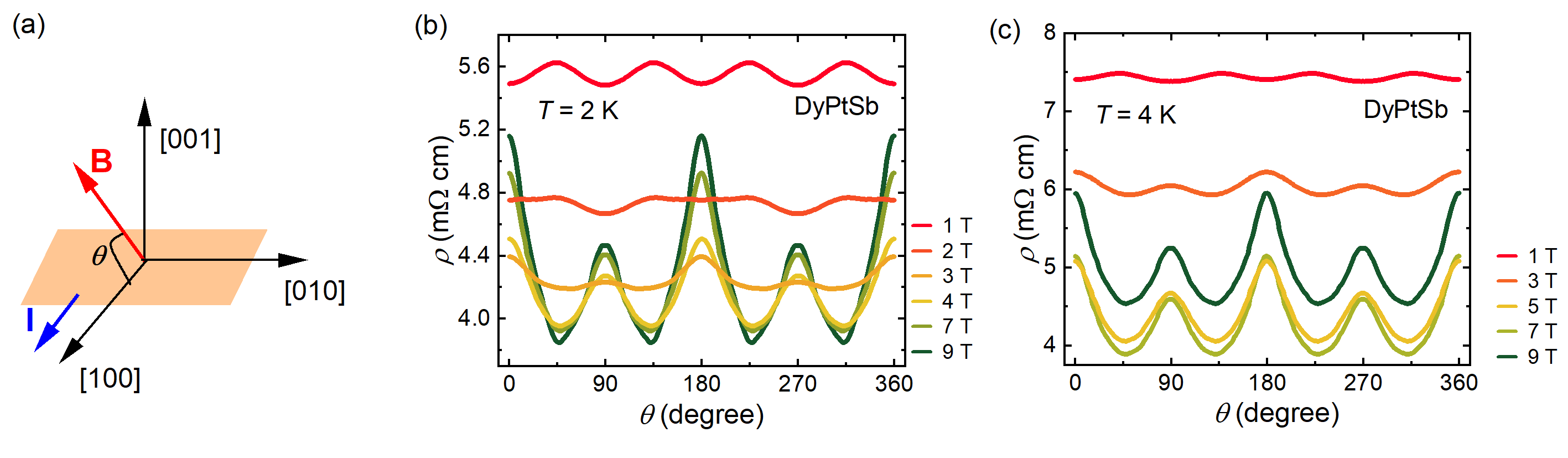}
    \caption{(a) The experimental configuration with current $\textbf{I} \parallel$ [100] and magnetic field $\textbf{B}$ rotates in (010) plane. The angular variation of electrical resistivity at (c) 2~K and (d) 4~K. }
    \label{fig:plane}
\end{figure*}

\begin{figure}[h!]
    \centering
    \includegraphics[width=0.5\linewidth]{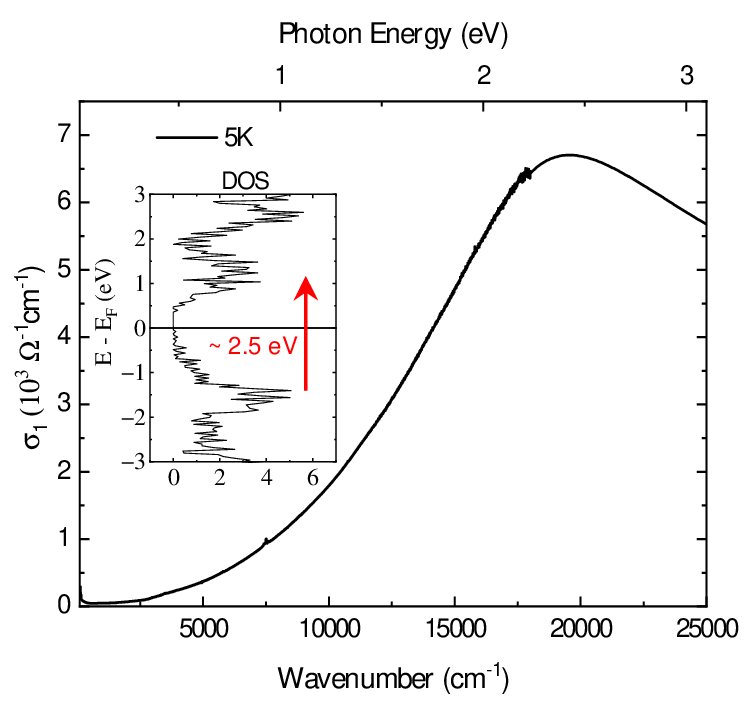}
    \caption{Real part of the optical conductivity $\sigma_1$ at 5~K with a broad absorption band centered at around 2.4~eV, which serves as an estimate for the 
    energy gap E$_{\mathrm{gap}}$. Inset: Density of states (DOS) as a function of energy for the nonmagnetic configuration. The vertical arrow illustrates the electronic transitions across E$_{\mathrm{gap}}\approx\,$2.5~eV.}
    \label{fig:oc}
\end{figure}

\begin{figure}[t]
    \centering
    \includegraphics[width=0.5\linewidth]{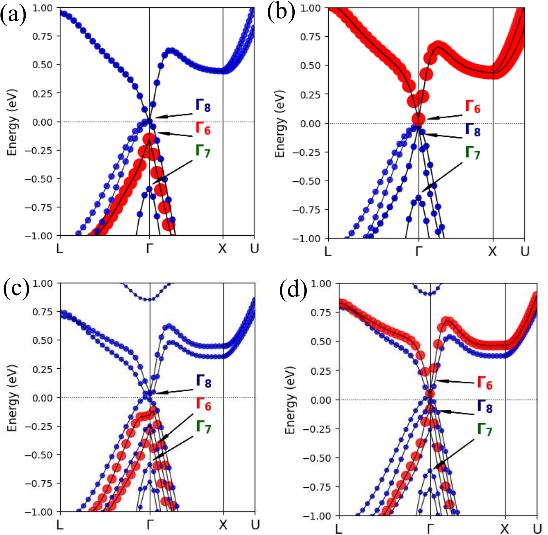}
    \caption{Band structures for (a-b) nonmagnetic and (c-d) ferromagnetic phases of DyPtSb calculated with GGA/GGA+$U$ for (a, c) the equilibrium and (b, d)  1\% compressed lattice parameter. The red and blue dots indicate the $s$- and $p$-type character of bands, respectively.} 
    \label{fig:BAND_GGA}   
\end{figure}

The Hall resistivity was further analyzed using the semiclassical Drude model (\ref{drude}). The experimental $\rho_{xy}(B)$ data at different temperatures was converted to Hall conductivity ($\sigma_{xy}$) using the formula $\sigma_{xy}$ = $\frac{\rho_{xy}}{\rho_{xx}^2 + \rho_{xy}^2}$. 
The fitted curves are shown in Figs.~\ref{fig:twoband} (a)-(e). Notably, at $T$ = 2~K, $\sigma_{xy}$ could not be fitted using the two-band model, it is expected because TMR at this temperature shows anomalous behavior in this field range (see the main text). 
But $\sigma_{xy}$ at 2~K can be described by three-band model. This procedure reveals two hole-type pockets and one electron-type pocket with carrier concentration $n_{h1}$ = 1.3$\times 10^{18}$ $\mathrm{cm^{-3}}$, $n_{h2}$ = 1.16$\times 10^{18}$ $\mathrm{cm^{-3}}$, $n_{e}$ = 9.18$\times 10^{17}$ $\mathrm{cm^{-3}}$ and mobilities  $\mu_{h1}$ = 691 $\mathrm{cm^2V^{-1}s^{-1}}$, $\mu_{h2}$ = 3873 $\mathrm{cm^2V^{-1}s^{-1}}$, $\mu_{e}$ = 4571 $\mathrm{cm^2V^{-1}s^{-1}}$. Our Hall conductivity analysis further validate the hypothesis of Fermi surface reconstruction in the AFM state.

\label{sec.Hall}
    \begin{equation}
    \sigma_{xy} = eB\sum_i^m\left[\frac{n_i\mu_i^2}{1+(\mu_iB)^2}\right]
    \label{drude}
    \end{equation}

\noindent where $\mathrm{n_i}$, and $\mathrm{\mu_i}$ denote the carrier concentration and mobility of the $i^{th}$ Fermi pocket. 
Temperature dependence of $\mathrm{n_h}$, $\mathrm{n_e}$, $\mathrm{\mu_h}$ and $\mathrm{\mu_e}$ in the temperature range 4-50~K is shown in Fig.~\ref{fig:twoband}~(f).

\newpage
\section{Angular variation of resistivity}
\label{sec.amr} 

\newpage
\section{Optical Conductivity \& Density of states}
\label{sec.ocd}

\section{Electronic structure from GGA calculations}
\label{sec.dft}

\clearpage

\bibliography{mybib.bib}


\end{document}